\documentclass[aps,prl,reprint,amsmath,amssymb,superscriptaddress,floatfix,nofootinbib,]{revtex4-2}
\usepackage{graphicx, xcolor}
\usepackage{bm}
\usepackage{bold-extra}
\usepackage{placeins}
\usepackage{needspace}
\usepackage{microtype}
\usepackage{hyperref}
\usepackage{booktabs, makecell, array}
\usepackage{xcolor}
\hypersetup{hidelinks}
\newcommand{\SF}{{SlotFlow-Max}}
\newcommand{\SFG}{{SlotFlow-GB}}
\newcommand{\SFM}{{SlotFlow-MBHB}}

\newcommand{\cell}[2][5.5cm]{\parbox[t]{#1}{\raggedright #2}}

\begin{document}
\title{\texorpdfstring{\SF{}}{SlotFlow--Max}: Amortizing Source Discovery in the LISA Global Fit}
\author{Niklas Houba}
\author{Arianna Renzini}
\affiliation{Department of Physics, ETH Z\"urich, 8093 Z\"urich, Switzerland}

\begin{abstract}
LISA will observe millions of overlapping gravitational-wave signals, of which thousands are expected to be individually resolvable. We show that source discovery can be amortized: \SF{} uses simulation-trained networks to propose variable-size sets of Galactic binaries and massive-black-hole binary mergers, followed by likelihood-based refinement. On the public Sangria data challenge, it recovers all 15 mergers and produces a Galactic-binary catalog comparable to established global fits over 0.3--30\,mHz, in 22 minutes on one four-GPU node (46 core-hour equivalents).
\end{abstract}

\maketitle
\renewcommand{\topfraction}{0.9}\renewcommand{\bottomfraction}{0.85}
\renewcommand{\textfraction}{0.06}\renewcommand{\dbltopfraction}{0.9}
\setcounter{topnumber}{3}\setcounter{dbltopnumber}{3}
\raggedbottom

\emph{Introduction.~--- } 
The Laser Interferometer Space Antenna (LISA) is an ESA-led space mission adopted in 2024 and planned for launch in 2035 that will observe the millihertz gravitational-wave sky for the very first time~\cite{amaro2017,lisa2024}. %
LISA is comprised of three spacecrafts exchanging laser beams while arranged in an equilateral triangle formation throughout the entire mission, with an arm length of 2.5 million km. %
Time-delay interferometry suppresses laser-frequency noise and yields combinations of the interspacecraft measurements sensitive to gravitational waves~\cite{tinto2021}. %
The LISA observing frequency band is expected to contain a multitude of overlapping signals of astrophysical~\cite{amaro2023astro} or cosmological~\cite{auclair2023} origin. %
In particular, massive black-hole binary (MBHB) mergers sweep loudly and rapidly across the band, while millions of Galactic binaries (GBs) in the Milky Way produce long-lived, nearly monochromatic signals. Of these, only thousands are individually resolvable, while the majority forms a confusion foreground~\cite{nelemans2001,karnesis2021}. %

The data analysis challenge is to search the data to identify as many signals as possible and infer their properties while keeping track of overlaps and correlations. %
This poses a large-scale transdimensional problem which requires a \emph{global fit}~\cite{cornish2005} approach where all sources are searched for and inferred simultaneously. %
Furthermore, new sources are identified as louder signals are fitted and subtracted. %
Existing pipelines, including GLASS~\cite{littenberg2023}, Erebor~\cite{katz2025}, Gee-Moo~\cite{deng2025}, and Strub et al.~\cite{strub2024}, address this through iterative searches combined with Bayesian sampling (GLASS, Erebor, and Gee-Moo) or likelihood optimization (Strub et al.); GLASS and Erebor also use reversible-jump sampling to explore varying numbers of GBs. %
These pipelines were recently applied to the LISA one-year mock data challenge ``Sangria''~\cite{baghi2022,ldc_sangria}, which contained a mixture of MBHBs and a realistic population of GBs, yielding broadly compatible recoveries. %
In the global fit context, likelihood sampling has been shown to be slow to converge, particularly when dealing with large and uncertain dimensionality and sub-optimal searches to obtain sampling proposals, and discovering new candidates throughout the analysis incurs repeated computational cost. %
To address this, neural methods have been explored for signal detection, separation, population inference, and parameter proposals~\cite{zhao2023,houba2024,houba2025sep,srinivasan2025,korsakova2024}, 
Yet whether \emph{learned discovery of an unknown number of sources} can scale to the complexity of a full LISA global fit remains an open question.

Here we demonstrate that it can with \SF~\cite{houba2026slotflowmax}. We focus here on two source classes, MBHBs and GBs, which exemplify the complexity of LISA data. \SF{} is then composed of two trained networks that propose two sets of sources with varying dimensionality: \SFM{}~\cite{houba2026slotflowmbhb} searches time windows for mergers, and \SFG{} (based on~\cite{houba2026gb}) searches frequency tiles for GBs. Once trained, each network is reused across the many windows or tiles of an observation, amortizing candidate discovery.  Explicit likelihood evaluations then test and refine the candidates. Subtracting the fitted signals reduces interference from stronger sources, allowing weaker ones to be found in subsequent searches. In the Sangria dataset, \SF{} recovers all 15 mergers and achieves GB recovery comparable to established global fits, in 22 minutes on a single four-GPU node.

Incorporating \SF{} in production-level samplers will drastically reduce computational costs and runtime of LISA {global} fit analyses, addressing one of the key data analysis challenges of this historic mission. %
More broadly, \SF{} presents a proof of principle potentially applicable wherever science is limited by large volumes of overlapping or confused signals.  

\begin{figure*}[!t]
 \centering\includegraphics[width=\textwidth]{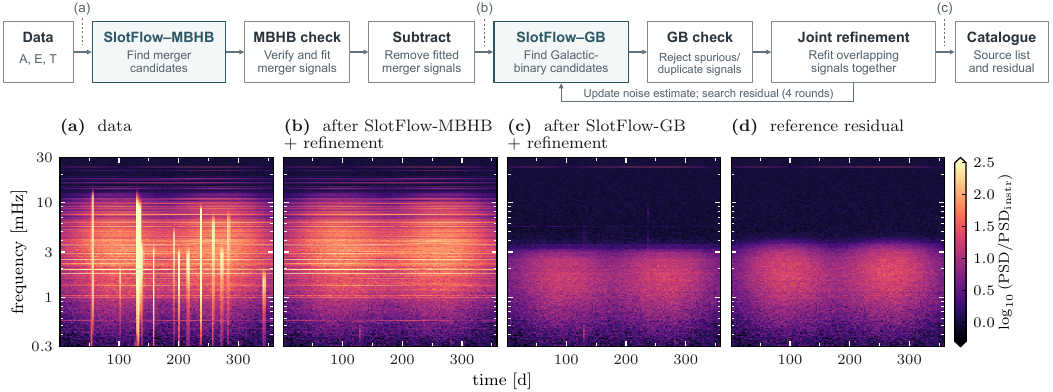}
\caption{Source discovery and subtraction in the LISA global fit. Top: \SF{} workflow, labeled for reference. Shaded blocks employ learned proposals. Bottom: Sangria dataset time--frequency heat maps at successive stages of the analysis of the PSD summed over channels \textcolor{black}{divided by} %
the mean instrumental noise PSD: (a) observed data; (b) data residual after merger search, refinement, and subtraction; (c) residual after additional GB search, refinement, and subtraction; (d) reference residual obtained by subtracting the resolvable GB according to the reference calculation described below. %
}
 \label{fig:tf}
\end{figure*}

\emph{Method.~--- } We represent the LISA data in the time-delay interferometry (TDI) channels $c\in\{A,E\}$ as
\begin{equation}
d_c(t)=n_c(t)+\sum_{i=1}^{N_{\rm GB}}h^{\rm GB}_{c,i}(t)
+\sum_{j=1}^{N_{\rm MBHB}}h^{\rm MBHB}_{c,j}(t),
\label{eq:data}
\end{equation}
where $d_c$ is the observed data, $n_c$ includes instrumental noise and the unresolved GB foreground, and $h^{\rm GB}_{c,i}$ and $h^{\rm MBHB}_{c,j}$ denote individual source signals. The numbers of individually modeled sources, $N_{\rm GB}$ and $N_{\rm MBHB}$, are unknown. We evaluate candidate source models using the Gaussian likelihood
\begin{equation}
\ln\mathcal L(\Theta)=-\tfrac12\bigl(d-h(\Theta)\,\big|\,d-h(\Theta)\bigr)
+\mathrm{const},
\label{eq:likelihood}
\end{equation}
where $h(\Theta)$ represents the relevant waveform model evaluated at parameters $\Theta$, and $(a|b)$ is the noise-weighted inner product over $A,E$~\cite{cornish2005}. %

A pipeline overview is presented in Figure~\ref{fig:tf}: \SF{} first uses \SFM{} to propose MBHB merger candidates, which are verified and refined through likelihood evaluations before subtraction from the data. 
\SFG{} then searches the remaining data in frequency tiles, proposing GB candidates that undergo likelihood verification and joint refinement. The fitted sources are subtracted, and the residual is searched again to identify further candidates. The networks thus determine where to search, while likelihood tests and selection rules determine which sources are found. 

\emph{Training learned source proposals.~--- }
\SFM{} and \SFG{} are trained on simulated data with known source parameters {(Appendix A)} and applied to the Sangria dataset with their weights fixed. %
Each training example uses an independently simulated Galactic population and noise level {(Appendix A)}. %
Each network predicts a fixed set of candidate \emph{slots}, each representing a potential source~\cite{locatello2020,houba2025slotflow,houba2026gb}. For each slot $k$, the network predicts an occupancy probability $p_k$ and a conditional parameter distribution $q_k(\theta\mid d)$, modeled by a normalizing flow~\cite{durkan2019}. During training, slots are optimally matched one-to-one to the injected sources, while unmatched slots are trained to remain unoccupied. The networks thereby learn to identify an unknown number of sources in the data and provide first estimates, i.e., learned proposals, for their parameters: %
slots are selected based on their occupancy probabilities, and samples from their parameter distributions provide starting points for subsequent likelihood-based analysis. %

\emph{MBHB search.~--- }
Each candidate MBHB merger is targeted through a \SFM{} slot, which predicts a merger time. %
The data around the candidate's predicted merger time are then searched for the expected signal evolution (a long inspiral followed by a merger and ringdown). %
We search the Sangria dataset in 15-day 50\% overlapping stretches, each padded to a full year with simulated instrumental noise and Galactic foreground to match the expected data length. %
Each merger proposed by \SFM{} is then tested against the observed data using matched-filter SNR, which measures how well a candidate waveform matches the data relative to the noise. %
For each proposal, we draw parameter samples from the network's predicted distribution and retain the proposal if its best-matching sample reaches SNR 12 and its signal cannot be assimilated by a louder nearby merger. These proposals are then refined through iterative likelihood evaluations. %
The fitted mergers are then subtracted from the data, starting with the loudest {(Appendix B)}.

\emph{GB search.~--- }
The GB signals remain nearly monochromatic in the LISA band, and are modulated over the year by the spacecrafts' orbital motion. %
\SFG{} analyzes 128-$\mu$Hz frequency bands of the TDI data through eight overlapping 160-day segments, resolving the frequencies while capturing the orbital modulation~\cite{houba2026gb}. To search 0.3--30\,mHz, we scan the spectrum in 1-$\mu$Hz steps. To avoid training a separate network for each band, each band is shifted to the network's reference frequency by an integer number of frequency bins and rescaled to its training noise level; the proposed frequencies are then shifted back. We retain only candidates within $\pm1\,\mu$Hz of each band's center, using the full 128-$\mu$Hz input to distinguish overlapping sources. One network covers 0.3--8\,mHz; a second, fine-tuned from the first on simulated data, covers 8--30\,mHz, where binaries can drift by more than one frequency bin over the year due to the Doppler modulation induced by the orbit. %
Since all proposals undergo likelihood verification, we retain slots with $p_k>0.05$.

\emph{Verification and joint refinement.~--- }
To distinguish genuine source candidates from \SFG{} from spurious noise or artifacts of louder binaries, we first refine each proposal through a local template search over frequency, inclination, and polarization near its predicted sky position. %
Candidates are retained if their matched-filter SNR exceeds 7 and they are not Doppler sidelobes of louder binaries (Appendix B). %
To account for signal overlap biases, the accepted sources are then refined jointly: {each source in turn is re-fitted to the data with all other sources subtracted}. %

{Each} source is fit by maximizing the matched-filter SNR over frequency, its derivative, and sky position, solving for amplitude, phase, inclination, and polarization analytically~\cite{jks1998}. %
After the fit, {the noise power spectral density is re-estimated from the residual}. %
Proposal SNRs are then re-calculated, and those reaching SNR 7 are added to the candidate source catalog; the same threshold defines the final catalog. %
An \emph{independence test} rejects candidates within $1\,\mu$Hz of a stronger source unless they still reach SNR 7 when that source is re-fitted without them. %
\SFG{} then searches the updated residual, repeating the cycle for four rounds (for simulated data the completeness gain saturates within this frame). %

\begin{figure}[t]
 \centering\includegraphics[width=\columnwidth,trim=0 4pt 0 0,clip]{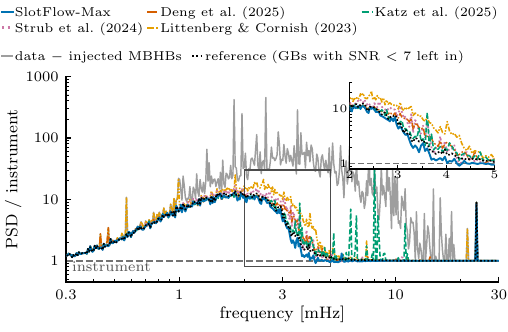}
 \caption{Residual power in Sangria data after subtracting point estimates from each final catalog, and the \emph{same injected} mergers, using common waveform conventions. Curves are normalized to instrument noise and averaged in logarithmic frequency bins. Gray: data after merger removal; black dotted: reference residual (i.e. the data minus the GBs resolvable under \texttt{GBconfusion}~\cite{cravioglio2026,gbconfusion}) with SNR $>7$. Inset: zoom into 2–5 mHz. The line at 23.6\,mHz, present in all residuals including the reference, is the alias of an injected 43-mHz binary outside the analyzed band. The loud missing binaries at high frequencies from Katz et al. (green) are expected to be verification binaries.}
 \label{fig:resid}
\end{figure}

\begin{figure*}[!t]
 \centering\includegraphics[width=\textwidth]{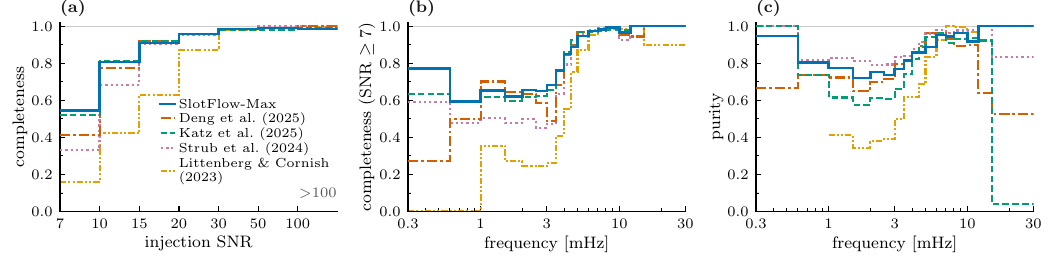}
 \caption{Comparison between completeness and purity across catalogs: each catalog entry is matched one-to-one to injected waveforms (scaled error $\delta<0.3$): (a) completeness versus injection SNR; (b) completeness versus frequency; (c) purity versus frequency {(Erebor's drop near 23.6\,mHz: fits to a data-generation artifact~\cite{katz2025})}. 
{Littenberg \& Cornish (2023) cover 1--18.6\,mHz; the 120 resolvable injections outside count as missed.}}
 \label{fig:recovery}
\end{figure*}

\begin{table*}[t]
\centering
\small
\caption{Computational cost of the end-to-end \SF{} analysis of the Sangria dataset over 0.3--30\,mHz on one GH200 node (four H100 GPUs), compared with published fits. Costs are converted to core-hour equivalents: ChEq\,=\,core-hours\,+\,36\,$\times$\,GPU-hours. Outputs, frequency coverage, hardware, and accounting differ, so these are not controlled speed-ups. }
\label{tab:sangria-cost}
\begin{ruledtabular}
\small
\setlength{\tabcolsep}{2pt}
\begin{tabular}{llllll}
  & \cell[2.95cm]{\textbf{\SF{}}} & \cell[2.95cm]{\textbf{Deng et al.\ (2025)}} & \cell[2.95cm]{\textbf{Katz et al.\ (2025)}} & \cell[2.95cm]{\textbf{Strub et al.\ (2024)}} & \cell[2.95cm]{\textbf{Littenberg \& Cornish (2023)}} \\
Method & \cell[2.95cm]{\textcolor{black}{Learned proposals, likelihood refinement}} & \cell[2.95cm]{\textcolor{black}{$\mathcal{F}$-statistic search, MCMC}} & \cell[2.95cm]{\textcolor{black}{Reversible-jump MCMC}} & \cell[2.95cm]{\textcolor{black}{Genetic-algorithm optimization}} & \cell[2.95cm]{\textcolor{black}{Trans-dimensional MCMC}} \\
Band & \cell[2.95cm]{0.3--30\,mHz} & \cell[2.95cm]{0.1--21.5\,mHz} & \cell[2.95cm]{full band} & \cell[2.95cm]{0.3--100\,mHz} & \cell[2.95cm]{0.03--23\,mHz} \\
Cost & \cell[2.95cm]{\textcolor{black}{21.7\,min; 40.7 core-h + 0.14 GPU-h}} & \cell[2.95cm]{\textcolor{black}{$\sim$20\,h on 1000 CPU cores}} & \cell[2.95cm]{\textcolor{black}{$\sim$7\,d on 4 GPUs + $\sim$12 CPUs}} & \cell[2.95cm]{\textcolor{black}{700 core-h (final step only)}} & \cell[2.95cm]{\textcolor{black}{$\sim$5\,d on $\sim$$10^3$ CPUs}} \\
\textcolor{black}{Cost covers} & \cell[2.95cm]{\textcolor{black}{Point estimates}} & \cell[2.95cm]{\textcolor{black}{Posterior sampling}} & \cell[2.95cm]{\textcolor{black}{Posterior sampling}} & \cell[2.95cm]{\textcolor{black}{Point estimates}} & \cell[2.95cm]{\textcolor{black}{Posterior sampling}} \\
ChEq & \cell[2.95cm]{$\approx$46} & \cell[2.95cm]{$\geq$20\,000} & \cell[2.95cm]{$\approx$26\,000} & \cell[2.95cm]{700 (final step only)} & \cell[2.95cm]{$\sim$$10^5$--$10^6$} \\
\end{tabular}
%
\end{ruledtabular}
\end{table*}


\emph{Results.~--- }We analyze 360 days of the Sangria dataset, containing about 29 million GBs and 15 MBHB mergers, over 0.3--30\,mHz. %
To compare GB recovery across pipelines, we define an injected binary as \emph{resolvable} if its SNR is at least 7 against an instrumental noise model plus the remaining Galactic foreground, as computed with the public package \texttt{GBconfusion}~\cite{cravioglio2026,gbconfusion}, which removes resolvable binaries (SNR$>7$) iteratively until the residual stabilizes~\cite{timpano2006,karnesis2021}. %
This yields 10\,370 sources and a reference residual (Appendix C) which provide our references for catalog comparison. %
This assumes perfect subtraction of the injected templates and is thus an optimistic target. %
We quantify and compare catalog recovery using two measures: \emph{completeness}, defined as the fraction of resolvable injected GBs which are recovered, and \emph{purity}, the fraction of catalog entries matching any injected GB. %
Binaries below the resolvability threshold can therefore contribute to purity, but not completeness.

\emph{MBHB catalog.~--- }\SF{} recovers all 15 injected mergers, with fitted-waveform overlaps $\geq0.996$ and no false entries. Searching for mergers first is important because their signals can obscure fainter GBs: between 1 and 6\,mHz, they contribute more power than all resolvable GBs combined. %
We verified that subtracting the estimated MBHB waveforms yields nearly the same GB recovery in an initial search pass as removing the injected waveforms perfectly ({Appendix C}).

\emph{GB catalog.~--- }We assess how well \SF{} recovers the injected GBs and compare its performance with established global-fit pipelines. To identify correctly recovered sources, we match the catalog entries with the injected signals one-to-one using a scaled waveform error that accounts for differences in amplitude, phase, and waveform shape(Appendix C). %
{According to this metric, \SF{} recovers 8121 of the 10\,370 expected resolvable GBs (78.3\% completeness), while 8729 of its 10\,571 catalog entries match an injection (82.6\% purity).} We apply the same matching criterion to the catalogs of (a) Deng et al.\ (2025)~\cite{deng2025}, (b) Katz et al.\ (2025)~\cite{katz2025}, (c) Strub et al.\ (2024)~\cite{strub2024}, and (d) Littenberg \& Cornish (2023)~\cite{littenberg2023}, obtaining completeness/purity of (a) 73.5\%/82.5\%, (b) 77.7\%/74.2\%, (c) 68.1\%/88.2\%, and (d) 50.5\%/64.1\% (see Fig.~\ref{fig:recovery}). For weaker resolvable GBs with estimated SNR 7--10 in the reference catalog, \SF{} recovers 54.5\%, compared with {(a) 41.5\%, (b) 51.9\%}, (c) 33.1\%, and (d) 16.1\%. {Note that these rates depend on each pipeline's catalog cut, e.g. in the case of (c) this is SNR 9 with respect to the fit's internal noise estimate, but SNR 7 for \SF{}, as in the reference.}

To account for differences in catalog selection, we compare completeness at matched purity by varying each pipeline's acceptance threshold (Appendix C). When requiring purity$\geq$80\%, \SF{} recovers 78.3\% of resolvable GBs, compared with (a) {73.5\%}, (b) {76.0\%}, and (d) 47.0\%\textcolor{black}{; (c) cannot be evaluated there, since its released catalog already has 88.2\% purity and contains no lower-ranked candidates}. %
\SF{} achieves the highest completeness up to about 85.5\% purity, beyond which Katz et al.\ (2025) performs better. %
At the 88.2\% purity of Strub et al.'s released catalog, fits (a), (b), and (c) all recover more sources than \SF{}. The relative performance also varies {with frequency}, as shown in Fig.~\ref{fig:recovery}, and according to the assumed noise spectrum (Appendix C), so no pipeline appears to perform best overall.

\textcolor{black}{To complement the completeness/purity comparison, we compare the residual GB signal left over by each fit (Fig.~\ref{fig:resid}). {This is calculated by subtracting the injected MBHBs and then GB point estimates from each fit~\cite{geemoo_zenodo,erebor_zenodo,strub2024,strub_zenodo,littenberg2023} from the original data.} We quantify the remaining power by the normalized excess $E=(\mathcal P_{\rm res}-\mathcal P_{\rm ref})/(\mathcal P_{\rm data}-\mathcal P_{\rm ref})$, where $\mathcal P_x=\sum_{c,k}|\widetilde d^{\,x}_{c,k}|^2$ is the power in $A,E$ over 0.3--20\,mHz of the catalog residual, the reference residual, or the data after merger subtraction; $E$ is thus the fraction of unsubtracted resolvable GB power. All catalogs leave less than 0.6\% ($-0.13\%$ for \SF{}; $+0.22\%$, $+0.19\%$, and $+0.52\%$ for (a), (c), and (d)), except (b) with 3.2\%. {Residuals built from catalog summary statistics are only qualitative: for sampling pipelines posteriors can split one binary over several templates, which possibly causes the excess in (b). \SF{}'s slightly negative $E$ arises because its threshold uses its own, lower residual noise, so it also removes sub-threshold binaries and some instrumental noise (Appendix C). The residual comparison is therefore only indicative, and a lower residual does not by itself imply better recovery.}} %


\emph{Summary and outlook.~--- }We demonstrate that neural source discovery presented in~\cite{houba2026gb} scales to a full LISA data challenge, recovering all 15 MBHB mergers and thousands of overlapping GBs. To our knowledge, this is the first demonstration of learned discovery of both source classes on a full LISA data challenge. %
Computational cost comparisons are presented in Table~\ref{tab:sangria-cost}: with our setup, \SF{} produces the final catalogs in 21.7 minutes, compared to the multiple hours required for other searches. %
{Specifically, the MBHB and GB stages take 11.5 and 34.4\,core-hour equivalents (ChEq) (6 and 16\,min); learned source proposals account for only 5.8\,ChEq, likelihood-based stages for 40.1\,ChEq.} %

By amortizing discovery while retaining waveform-likelihood refinement, \SF{} offers an efficient discovery stage ideal to warm-start or obtain proposals for trans-dimensional posterior inference in global fit implementations. %
As the complexity of the data grows, this may become a bare necessity for global fits to run and converge in practical time-scales. %
Results across varying GB foregrounds and \textcolor{black}{noise perturbations outside the training distribution} %
are encouraging {(Appendix D)}. More broadly, source discovery in high and trans-dimensional parameter space can be amortized without loss of catalog purity.


\newpage
\emph{Data availability.~--- }The Sangria data~\cite{ldc_sangria} and the {catalogs of Deng et al.\ (2025), Katz et al.\ (2025)}~\cite{geemoo_zenodo,erebor_zenodo}, and Littenberg \& Cornish (2023)~\cite{littenberg2023,glass_zenodo} are public; Strub et al.'s catalog is their LDC2a submission, provided by the authors~\cite{strub2024,strub_zenodo}; code, trained networks, configurations, catalogs, and numerical products underlying the reported analysis {will be made publicly available upon publication of this article}. \hspace{5pt}\emph{Acknowledgments.~--- } This research was funded by the Gravitational Physics Professorship at ETH Z\"urich and supported by the SIGMA-GW grant of the Swiss AI Initiative. We thank {Michele Vallisneri, Nikolaos Karnesis, and Stefan Strub for valuable comments on the manuscript, and} the LISA Simulation Working Group and the LISA Simulation Expert Group. The authors gratefully acknowledge the LISA Distributed Data Processing Center (DDPC) for scientific input. Computations were performed on ETH Z\"urich's Euler cluster and the Alps supercomputer at CSCS under projects a0188, a0304, and go122. ChatGPT (OpenAI, GPT-6) assisted with manuscript drafting, and Claude (Anthropic, Claude Opus~5.5) with figure-generation code, under author supervision. The authors verified the numerical results and figures and take full responsibility for the content.

\bibliography{references}


\section*{End Matter}
\FloatBarrier

\textit{Appendix A: Network training.~---} For the GB search, we start from \SFG{}~\cite{houba2026gb}, pretrained on overlapping GB signals near 3\,mHz in second-generation TDI data with fixed instrumental noise and no Galactic foreground. Sangria uses TDI-1.5; for constant, equal arms, the two generations differ by a frequency-dependent factor that acts on signal and noise alike and varies little across a narrow band, so the pretrained network is a suitable starting point. We continue training all network weights on 190\,000 simulated TDI-1.5 examples, retaining the architecture, slot matching, and training objective but halving the initial learning rate to $2\times10^{-4}$. %
To account for the frequency dependence of the Galactic foreground and source density, we draw the center frequencies of the training bands between 0.5 and 8\,mHz, half uniformly and half log-uniformly. %
Each example is generated from a 128-$\mu$Hz band of an independently simulated Galactic population of $10^7$--$10^8$ binaries with $dN/df\propto f^{-11/3}$\textcolor{black}{, an exponential disc of scale length 2--4\,kpc and scale height 0.1--0.3\,kpc plus a Gaussian bulge holding 0--40\% of the binaries, and log-normal chirp masses $\mathcal M$ (median 0.2--0.5\,M$_\odot$, width 0.1--0.3\,dex); amplitudes and frequency derivatives follow as $A\propto\mathcal M^{5/3}f^{2/3}/d$ and $\dot f\propto\mathcal M^{5/3}f^{11/3}$, except for a 0--20\% fraction of mass-transferring binaries with $\dot f<0$, and orientations are isotropic}. %
The population realization %
and instrumental-noise levels vary between examples. %
The network is trained to identify binaries near the band center with SNR above 7 against instrumental noise plus Galactic foreground. %
To model interference from other binaries, we simulate all binaries with instrumental-noise SNR above 2 individually and fainter ones as Gaussian noise. %
As in the search, each simulated band is shifted to the network's reference frequency and rescaled to the pretraining noise level. %
At higher frequencies, Doppler modulation and intrinsic frequency derivatives alter the waveforms, so we obtain a second network by fine-tuning the first further on 60\,000 examples across 8--28\,mHz, with frequency derivatives of either sign. %
Of the roughly 29\,700 windows per search, the first network covers some 7700 below 8\,mHz, the second some 22\,000 at 8--30\,mHz. %
To account for population uncertainty, we vary the slope of the Galactic frequency distribution in these simulations, $dN/df\propto f^{-s}$ with $s\in[2.5,11/3]$. %
For the MBHB search, we train \SFM{} from scratch with the slot-based framework and training objective of \SFG{}~\cite{houba2026gb}, but with a normalizing flow over ten MBHB parameters. %
Each training example is a simulated one-year TDI-1.5 observation containing zero to four mergers, drawn from a set of 50\,000 precomputed IMRPhenomD waveforms. %
These cover detector-frame total masses of $10^6$--$5\times10^7M_\odot$, mass ratios 1--10, aligned spins $|\chi|\leq0.99$, and isotropic sky positions and orientations, with distances rescaled so that the SNRs span about 10 to $10^4$. %
New combinations of mergers, foreground, and noise are drawn in every epoch, so the network sees about four million different observations. Each observation contains a Galactic foreground, taken from one of 32 simulated Galactic populations with varied power and annual modulation, and instrumental noise with varied amplitudes and spectral shape. Neither network was trained on Sangria's injected signals, their parameters, or its noise realization, but both use its waveform models, orbits, and TDI conventions, and Sangria informed several training and analysis choices (Appendix D).

\textit{Appendix B: Source search and refinement.~---} \emph{Mergers.} Since Sangria holds more mergers than the training observations, we apply the trained \SFM{} network to overlapping 15-day stretches separated by 7.5 days. Since the network requires a one-year input, we embed each observed stretch at its original time within a simulated year containing only instrumental noise and Galactic foreground, generated from power spectra estimated from the observation; the stretch itself is unchanged, and the padding serves only to generate proposals. We retain candidates with occupancy probability $p_k>0.3$. To avoid duplicates, we keep each candidate only from the stretch centered closest to its predicted merger time and merge candidates with similar merger times across repeated network evaluations. To uncover weaker mergers obscured by stronger signals, we repeat the network evaluation with the previously proposed mergers masked in its input\textcolor{black}{, i.e., replaced by simulated noise over the hours around each proposed merger time. Unlike subtraction, masking does not require accurate waveforms; mergers are subtracted only after refinement}. %

For each candidate, we draw 1024 sets of source parameters from the network-predicted distribution. We first test 256 of these waveforms against the data, maximizing the matched-filter SNR analytically over amplitude and phase and masking intervals around louder candidates so that their signals do not contribute. We require an overall SNR above 12\textcolor{black}{, set conservatively during development above the highest SNR of spurious candidates seen there (about 8) and then kept fixed}. %
To ensure that the candidate matches the data at both low and high frequencies, we split its waveform at the frequency where half of its expected squared SNR has accumulated and require an SNR above 5 on either side. To distinguish nearby mergers, we repeat the test after subtracting the waveform of any louder accepted candidate within 24\,h.

For each surviving candidate, we evaluate all 1024 parameter samples and start a local search from the highest-SNR one, followed by likelihood maximization over all eleven waveform parameters, including the coalescence phase. We repeat the acceptance test after subtracting the refined waveforms of louder mergers within 72\,h and refit the remaining candidates. Finally, we subtract the mergers in order of decreasing SNR, adjusting the amplitude and phase of each waveform to the residual left by the preceding subtractions. Candidates whose amplitude falls below half its previous estimate are rejected, as their signal may be residual merger power or noise.

\emph{Galactic binaries.} In the merger-subtracted data, we search with \SFG{} and verify each proposal by locally maximizing the matched-filter SNR. Below 6\,mHz, fewer than 1\% of resolvable GBs change their intrinsic frequency by more than one Fourier bin over the observation. We therefore hold the frequency derivative and, to reduce dimensionality, the sky position fixed at their predicted values, optimizing frequency, inclination, and polarization and maximizing analytically over amplitude and phase. Above 6\,mHz, we allow all source parameters to vary, maximizing analytically over the four amplitude parameters. We retain candidates with SNR above 8 and keep only the strongest among duplicates within 40\,nHz. To distinguish nearby binaries from Doppler sidelobes, candidates within 2\,$\mu$Hz of a stronger source must exceed the same SNR threshold after projecting out the louder templates. Because subtracting binaries reveals weaker signals and fitting overlapping binaries together improves their estimates, we alternate discovery and refinement. After searching the merger-subtracted data and the residual left by the verified GBs, we perform four refinement cycles. In each cycle, we refit overlapping sources with the other fitted signals subtracted, optimize closely spaced pairs of strong sources jointly, and repeat weak-source optimizations from alternative frequencies and sky positions. We then \textcolor{black}{re-estimate the noise power spectral density as a running median of the residual power, which falls as binaries are subtracted and sets the confusion noise for the remaining candidates,} and reconsider previously unused network proposals, adding candidates that now reach SNR 7, starting with the highest SNR. %
Two rounds of such additions are performed per cycle, each followed by refinement, noise estimation, and the independence test described in the main text. Before each of the last three cycles, we search the updated residual again with \SFG{} (five network searches in total); the final catalog threshold is SNR 7. Further numerical settings are documented with the code~\cite{houba2026slotflowmax}.

\textit{Appendix C: catalog evaluation.~---} We use the 10\,370 resolvable GBs identified by \texttt{GBconfusion}~\cite{cravioglio2026,gbconfusion} at its default settings as our reference population. We match catalog entries to a larger population of 91\,774 injected binaries, including all that can reach an instrumental-noise SNR of 5. Completeness is the fraction of reference binaries recovered; purity is the fraction of catalog entries matched to the larger population. For catalog and injected waveforms $s$ and $i$ within 1\,$\mu$Hz, we compute the scaled waveform error~\cite{strub2024} $\delta=(s-i|s-i)/(\rho_s\rho_i)$, where $\rho_h^2=(h|h)$, using the total noise spectrum of the reference population and leaving the reported phases unchanged. Among pairs with $\delta<0.3$, we find the one-to-one assignment that maximizes the number of matches and then minimizes their total error. To compare catalogs at equal purity, we vary their acceptance thresholds and interpolate completeness linearly in purity. \textcolor{black}{Defining resolvability with three other noise spectra (the spectrum fitted by Deng et al.\ (2025), an estimate from Sangria's instrumental noise and Galactic foreground, and \texttt{GBconfusion} with Sangria's instrumental noise instead of its default model) gives} 8779--13\,329 resolvable GBs and preserves the ranking of the released catalogs. %
The initial GB search recovers 12.3\% of the reference binaries with mergers present and 20.3\% after subtracting either the fitted or injected mergers. The \SF{} residual lies 7\% and 19\% below the reference in power at 1--3 and 3--4\,mHz (Fig.~2). %
To distinguish the subtraction of sub-threshold signals from the noise fit, we correlate the difference between the fitted and reference GB waveforms with the remaining injected signals and instrumental noise. Of the summed noise-weighted cross terms, sub-threshold GBs in the matching population account for 91\% and 76\% in the two bands, instrumental noise for 7\% and 23\%, and the remaining GBs for the rest: the difference tracks mainly real sub-threshold signals, but also noise.

\textit{Appendix D: Robustness to training assumptions.~---} 
To test robustness to departures from the training assumptions, we add Gaussian noise that triples the instrumental-noise power at 1--6\,mHz, introducing a spectral shape neither assumed in training nor captured by the noise fit. The additional noise reduces the number of resolvable GBs from 8366 to 5956. Without retraining the networks or changing the analysis settings, we recover 82.0\% of these binaries, compared with 77.4\% of the original reference population. %
Fewer sources are recovered overall, but not a smaller fraction of the \emph{resolvable} ones. Sangria informed several training choices. The larger number of bright GBs above 3\,mHz in Sangria motivated a wider range of slopes for the Galactic frequency distribution used in training. Comparing preliminary catalogs with the injected sources led us to revise the GB frequency-derivative bounds and to add the high-frequency network. 
Robustness to other departures, such as nonstationary noise, variable-arm TDI, and data gaps, remains untested.

\end{document}